\documentclass[aip,apl,reprint,a4paper,floatfix,amsmath,amssymb,amsfonts,noshowpacs,citeautoscript]{revtex4-2}

\usepackage{newtxtext,newtxmath}
\usepackage[T1]{fontenc}
\usepackage{graphicx}
\usepackage[dvipsnames]{xcolor}
\usepackage{soul} 
\usepackage{floatrow}
\usepackage[
,textwidth=17.5cm
,textheight=23.5cm
,verbose
,pdftex
]{geometry}
\usepackage{xspace}

\usepackage[pdftex]{hyperref}
\hypersetup{
  pdftitle={SLCFET},
	colorlinks,
	citecolor=blue,
	linkcolor=blue
	}

\makeatletter
\newcommand*{\refig}[2]{\hyperref[#1]{\ref*{#1}(#2)}}
\makeatother

\DeclareMathAlphabet{\mathsf}{OT1}{\sfdefault}{m}{n}
\SetMathAlphabet{\mathsf}{bold}{OT1}{\sfdefault}{b}{n}
\DeclareUnicodeCharacter{2212}{-}

\begin{document}
\graphicspath{{./figures/}}
\title{Multiple-channel AlScN/GaN field-effect transistors}

\author{Aias~Asteris}
\email[Electronic mail: ]{aa2484@cornell.edu}
\affiliation{\hbox{Department of Materials Science and Engineering, Cornell University, Ithaca, New York 14853, USA}}

\author{Kazuki Nomoto}
\email[Electronic mail: ]{kn383@cornell.edu}
\affiliation{\hbox{School of Electrical and Computer Engineering, Cornell University, Ithaca, New York 14853, USA}}

\author{Thai-Son~Nguyen}
\affiliation{\hbox{Department of Materials Science and Engineering, Cornell University, Ithaca, New York 14853, USA}}

\author{Chandrashekhar Savant}
\affiliation{\hbox{Department of Materials Science and Engineering, Cornell University, Ithaca, New York 14853, USA}}

\author{Yu-Hsin Chen}
\affiliation{\hbox{Department of Materials Science and Engineering, Cornell University, Ithaca, New York 14853, USA}}

\author{{Timothy Vasen}}
\affiliation{\hbox{{Northrop Grumman Mission Systems Advanced Technology Laboratory, Linthicum, Maryland 21090, USA}}}

\author{{Emmanuel Dokyi}}
\affiliation{\hbox{{Northrop Grumman Mission Systems Advanced Technology Laboratory, Linthicum, Maryland 21090, USA}}}

\author{{Patrick Shea}}
\affiliation{\hbox{{Northrop Grumman Mission Systems Advanced Technology Laboratory, Linthicum, Maryland 21090, USA}}}
\author{Huili G.~Xing}
\affiliation{\hbox{School of Electrical and Computer Engineering, Cornell University, Ithaca, New York 14853, USA}}
\affiliation{\hbox{Department of Materials Science and Engineering, Cornell University, Ithaca, New York 14853, USA}}
\affiliation{\hbox{Kavli Institute at Cornell for Nanoscale Science, Cornell University, Ithaca, New York 14853, USA}}

\author{Debdeep~Jena}
\email[Electronic mail: ]{djena@cornell.edu}
\affiliation{\hbox{School of Electrical and Computer Engineering, Cornell University, Ithaca, New York 14853, USA}}
\affiliation{\hbox{Department of Materials Science and Engineering, Cornell University, Ithaca, New York 14853, USA}}
\affiliation{\hbox{Kavli Institute at Cornell for Nanoscale Science, Cornell University, Ithaca, New York 14853, USA}}

\begin{abstract}
Multiple-channel field-effect transistors based on aluminum scandium nitride (AlScN)/ gallium nitride (GaN) heterostructures stand as a promising avenue for next-generation high-frequency applications. 
In this work, we demonstrate prototype AlScN/GaN super-lattice castellated field-effect transistors (SLCFETs) employing three-channel heterostructures grown by molecular beam epitaxy, and report  their direct current (DC) and small-signal radio frequency (RF) characteristics.
Normalized by active channel width, peak on-current of 3.83 A/mm, cut-off frequency ($f_{\rm T}$) of {31.2} GHz and maximum oscillation frequency ($f_{\rm MAX}$) of 17.7 GHz are measured.
{ These results establish AlScN/GaN SLCFETs as a viable platform for next-generation RF devices, motivating further optimization of substrate and epitaxial growth strategies.}
\end{abstract}

\maketitle



Multiple-channel field-effect transistors (MCFETs) based on III-nitride semiconductors have been proposed for the next generation of high-speed and high-power electronics.
{ MCFETs exploit the parallel formation of multiple two-dimensional electron gases (2DEGs), while preserving individual channel mobility, to overcome trade-offs that conventional architectures impose on device performance and prevent full utilization of the gallium nitride (GaN) platform.}\cite{Howell2014,Howell2016,Shinohara2019,Ma2019_multi,Chang2020,Nela2021,Howell2023}
MCFETs based on aluminum gallium nitride (AlGaN)/GaN heterostructures have been explored for radio-frequency (RF) amplifier and switch applications{, achieving record high output power ($P_{\rm out}>10$ W/mm up to 94 GHz), as well as attractive switching figure of merit ($F_{\rm co}> 2$ THz).\cite{Howell2014,Chang2019,Howell2023}
Their utility extends to power electronics, exhibiting large breakdown voltages above 1 kV, and low specific on resistance below 0.5 m$\Omega$ cm$^{-2}$ for a figure of merit above 4 GW/cm$^{2}$.\cite{Ma2019_multi,Nela2021}
}

Along this direction, aluminum scandium nitride (AlScN) is a prominent candidate for the barrier material of GaN-based MCFETs.
Strong polarization, ultra-wide band gap, high dielectric constant, lattice-matching and epitaxial growth compatibility with GaN\cite{Akiyama2009,Hoglund2010,Wang2020,Nguyen2024} enable miniaturized epitaxial configurations of minimal strain, with high total mobile carrier densities, for reliable electronic devices with enhanced power handling capabilities.
Recent works have focused on the epitaxial growth and transport properties of multi-channel  systems,\cite{Nguyen2025,Duarte2025,Asteris2026} 
achieving record-low sheet resistances below $100~ \Omega/\square$ at 300 K or  $30~\Omega/\square$ at 2 K.
These unique properties of AlScN establish its potential for integration in next-generation GaN-based electronics.

While the utility of single-channel AlScN/GaN field-effect transistors has been showcased in several advanced applications, its multi-channel counterpart has remained unexplored.
Prior works have investigated the direct current (DC) and small-signal radio-frequency (RF) performance of single-channel AlScN/GaN high electron mobility transistors (HEMTs), achieving high on-currents up to 4 A/mm, cut-off frequencies up to 173 GHz and maximum oscillation frequencies up to 321 GHz.\cite{Green2019,Kazior2019,Tahhan2022,Casamento2022_ferrohemts,Krause2023,NguyenNomoto2024,Nomoto2025}
Large-signal RF measurements have revealed output power above 8 W/mm, with power-added efficiency up to 49\% at 30 GHz.\cite{Tahhan2022,Krause2023}
However, AlScN/GaN MCFETs have not yet been investigated in a similar capacity.
{ Agtas et al.\cite{Agtas2026} have recently demonstrated multiple-channel transistors based on AlScN/GaN heterostructures with promising performance, motivating further investigation of this platform.}

In this work, we demonstrate the development of super-lattice castellated field-effect transistors (SLCFETs) based on three-channel AlScN/GaN heterostructures, and report their DC, pulsed DC, and small-signal RF performance.
Normalized by device footprint of $W_{\rm g} = 50$ $\mu$m, we report on-current densities up to 0.88 A/mm, increased to 3.83 A/mm when normalized by the active channel region of $W_{\rm eff}= 11.5$ $\mu$m, and show cut-off frequency of {31.2 }GHz and maximum oscillation frequency of 17.7 GHz.
Though this first prototype falls short of the theoretical performance potential of AlScN SLCFETs, these results lay the foundation for the material and device processing technology.

\begin{figure*}[ht!]
    \centering
    \includegraphics[width=1\linewidth]{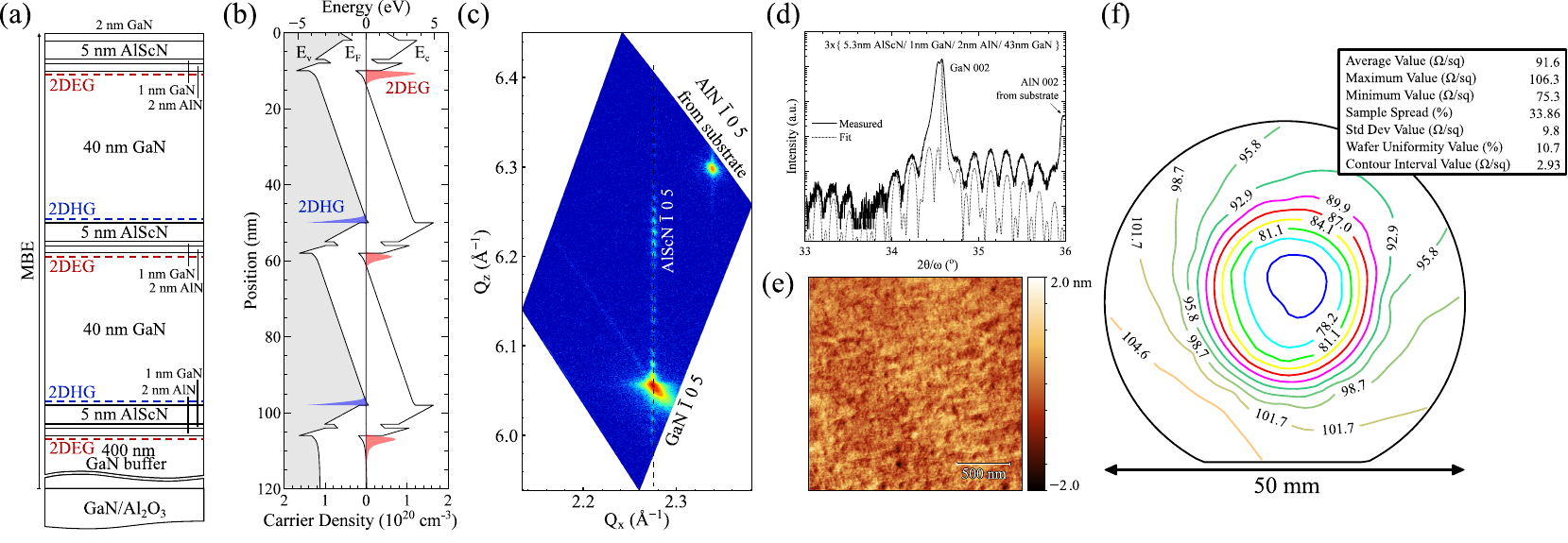}
    \caption{(a) Cross-sectional schematic of three-channel 5 nm AlScN/ 1 nm GaN/ 2 nm AlN/ 40 nm GaN heterostructure used in this work, and (b) corresponding energy band diagram. (c) Reciprocal space map about the GaN $\bar105$ peak confirming pseudomorphic growth. (d) Symmetric $2\theta-\omega$ X-ray diffraction scan demonstrating strong interference fringes indicating sharp interfaces and near-nominal layer thicknesses. (e) $2\times2$ $\mu$m$^{2}$ atomic force microscopy image with rms roughness of 0.38 nm. (f) Measured sheet resistance over the 50 mm wafer area.}
    \label{fig1}
\end{figure*}

Figure \ref{fig1} details the multiple-channel AlScN/GaN heterostructure employed in this work.
As schematically shown in {Fig.~\ref{fig1}(a)}, it utilizes three periods of 5 nm AlScN barriers and 40 nm GaN channels, separated by 1 nm GaN/ 2 nm AlN interlayers grown by molecular beam epitaxy (MBE) on a 50 mm GaN-on-sapphire substrate.
The growth process of this stack is described in our previous work \cite{Asteris2026}.
{Fig.~\ref{fig1}(b)} shows the numerically calculated energy band diagram and mobile carrier distribution, predicting the formation of a two-dimensional electron gas within each channel.
Structural characterization (Fig.~\ref{fig1}(c)-(e)) indicates pseudomorphic growth, sharp interfaces and smooth surface morphology.
Contactless sheet resistance measurements (Fig.~\ref{fig1}(f)) reveal minimum and average sheet resistances of 75 and  92 $\Omega/\square$ with a wafer-level uniformity of 10.7\%.
{ For the specific substrate used in device fabrication, Hall-effect measurements reveal a sheet resistance of $R_{\rm sh}= 86$ $\Omega/\square$ and total 2DEG density of $n_{\rm s}=4.87\times10^{13}$ cm$^{-2}$, corresponding to carrier mobility of $\mu_{\rm n}=1500$ cm$^{2}$/V$\cdot$s.}

\begin{figure}[ht!]
    \centering
    \includegraphics[width=1\linewidth]{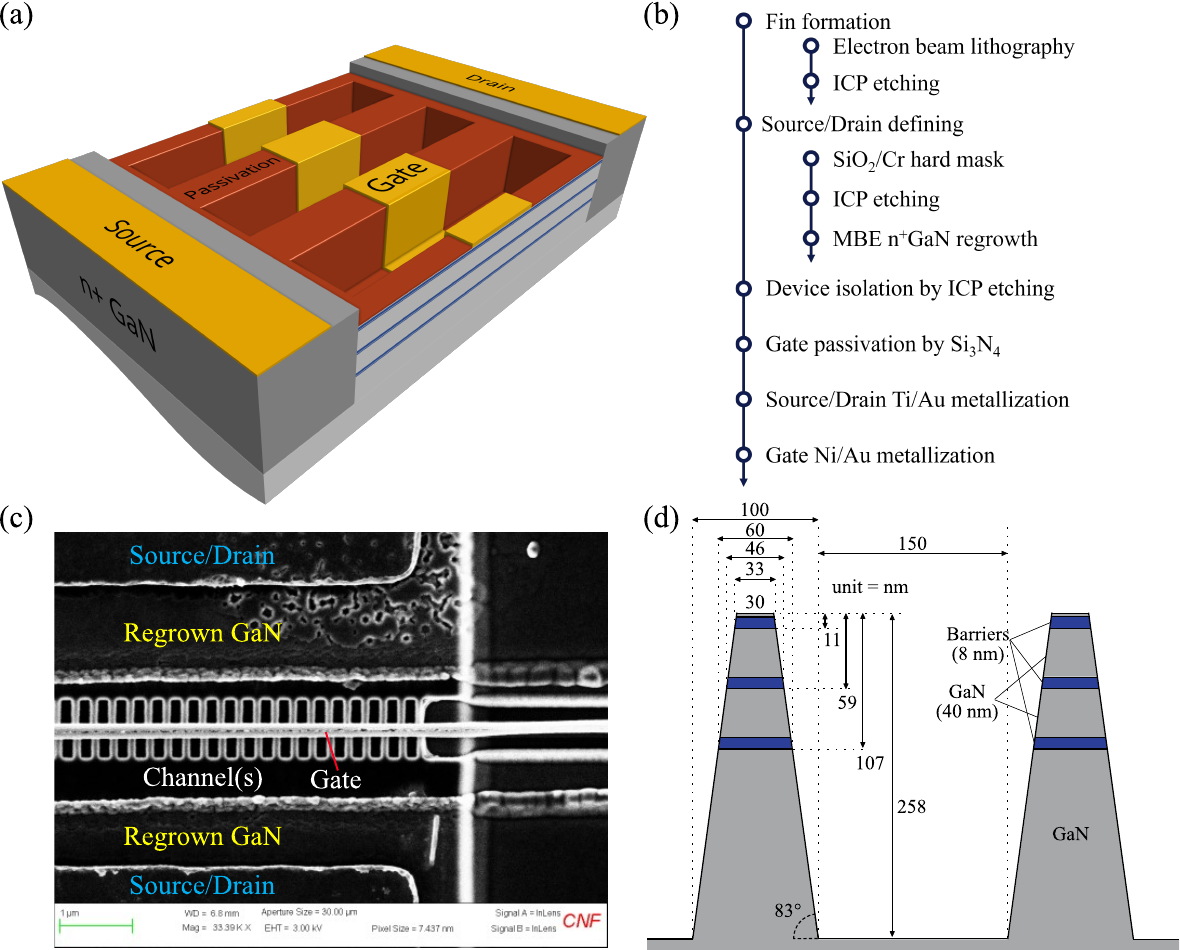}
    \caption{(a) Device schematic of a three-channel super-lattice castellated field-effect transistor (SLCFET). (b) Device fabrication process flow. (c) Scanning electron microscopy image of a fabricated AlScN/GaN SLCFET. (d) Cross-sectional schematic of SLCFET fins.}
    \label{fig2}
\end{figure}

The SLCFET architecture and device fabrication process flow are shown in Fig.~\ref{fig2}(a) and (b) respectively. 
Electron-beam lithography (EBL) was used to define the fin structures, which were then etched using BCl$_3$/Cl$_2$-based inductively coupled plasma (ICP) to a depth of 230 nm.
Next, source/drain regions were defined using a SiO$_2$/Cr hard mask followed by ICP etching into the GaN buffer layer.
Selective n$^{+}$GaN ($N_{\rm d}\approx 10^{20}$ cm$^{-3}$) regrowth was carried out by MBE to form low-resistance contacts.
Device isolation was then performed by ICP etching.
A stoichiometric Si$_3$N$_4$ film of 15 nm was used as the gate dielectric deposited by low-pressure chemical vapor deposition (LPCVD).
Post passivation, source/drain ohmic contacts were formed by Ti/Au deposition and, finally, Ni/Au was used for gate metalization to complete the SLCFET fabrication.
{Fig.~\ref{fig2}(c)} shows a scanning electron microscopy (SEM) image of the finalized device, while {Fig.~\ref{fig2}(d)} schematically depicts the obtained fin-shape highlighting their slanted profile. 
The fabricated device has regrown n$^+$GaN source-drain distance $L_{\rm sd}$ of 2 $\mu$m, and fin length $L_{\rm fin}$ of 820 nm.
The gate width, $W_{\rm g}$, is 50 $\mu$m, and the gate length, $L_{\rm g}$, is 200 nm.
Enclosed within the device footprint are 192 conductive fins, each of approximately 60 nm in width (Fig.~\ref{fig2}(d)), corresponding to an active channel width, $W_{\rm eff}$, of 11.5 ${\mu}$m.

The DC characteristics of the device were assessed utilizing a Keithley\textregistered~4200 semiconductor characterization system, and RF measurements were conducted with an Agilent Technologies\textregistered~E8364B network analyzer.
RF scattering parameters were acquired across a frequency range of 50 MHz to 50 GHz, with calibration performed using short, open, load, and through impedance standards on an alumina substrate.
Parasitic effects were de-embedded through the use of fabricated open and short test structures present on the same sample.


\begin{figure*}[ht!]
    \centering
    \includegraphics[width=0.80\linewidth]{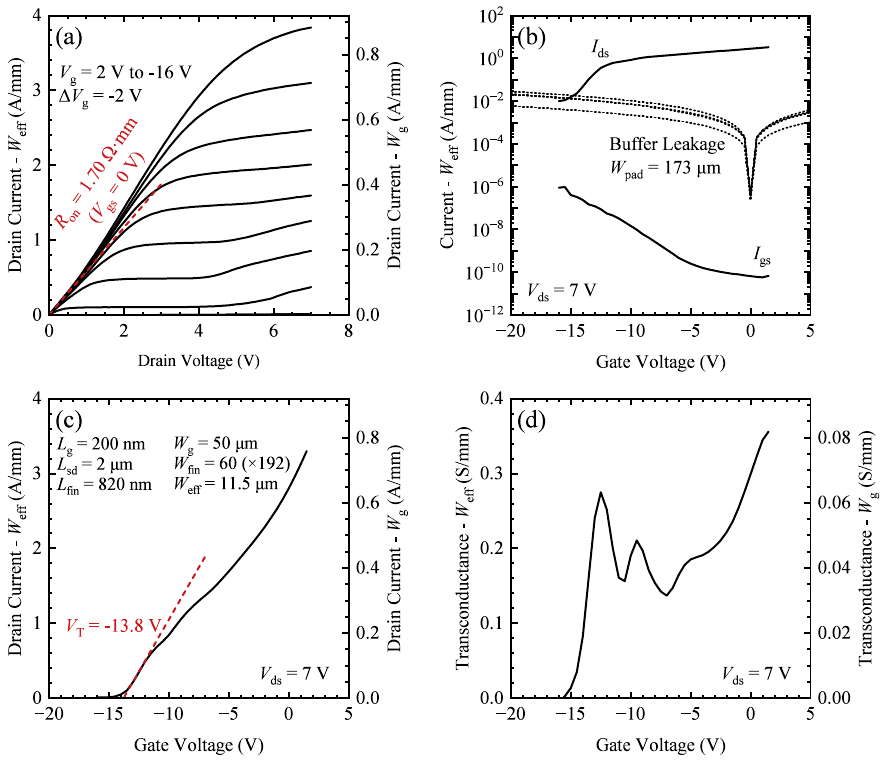}
    \caption{(a) Output characteristics, transfer characteristics in (b) log and { (c) linear} scale, including buffer and gate leakage, and (d) transconductance of a three-channel AlScN/GaN SLCFET with $L_{\rm sd}=2$ $\mu$m, $L_{\rm fin} = 820$ nm, and $L_{\rm g} = 200$ nm. 
    The left axis on each figure is normalized by the effective channel width of $W_{\rm eff} = 11.5$ $\mu$m, while the right one is normalized by $W_{\rm g} = 50$ $\mu$m.}
    \label{fig3}
\end{figure*}

The DC performance of the device is shown in Figure \ref{fig3}.
Fig.~\ref{fig3}(a) shows the $I_{\rm d}-V_{\rm ds}$ output characteristics measured for $V_{\rm ds}=0$ to 7 V, and $V_{\rm gs}=2$ to $-16$ V, with $\Delta V_{\rm gs} = -2$ V.
The characteristics are normalized with respect to both $W_{\rm eff} = 11.5$ ${\mu}$m and $W_{\rm g}=50$ ${\mu}$m.
For the former, the $I_{\rm d,max} = 3.83$ A/mm, while for the latter $I_{\rm d,max} = 0.88$ A/mm.
The on-resistance, extracted at $V_{\rm gs}=0$ V, is $R_{\rm on} = 1.70$ $\Omega$ mm, and $R_{\rm on} = 7.39$ $\Omega$ mm, respectively.

{The observed under-performance relative to AlGaN/GaN SLCFETs and AlScN/GaN HEMTs can be attributed to several device-specific phenomena inherent to the tri-gate SLCFET architecture. 
First, the reduced filling factor (${\rm FF}\equiv W_{\rm eff}/W_{\rm g}=0.23$), defined as the ratio of active channel width to device footprint, diminishes the cross-sectional area available for current conduction and promotes current crowding near the fin edges, degrading performance. 
Increasing the fin count within the same device footprint to achieve FF above 0.5 would enhance the effective source injection width and nearly double the output current.\cite{Ma2019}
Second, the ungated fin regions introduce substantial access resistance, likely arising from sidewall depletion due to interfacial charged states along the fin periphery.\cite{Im2013_Nov,Im2020,Raj2023}
Shorter fin lengths combined with overlapping gate designs are expected to mitigate access resistance, enabling lower $R_{\rm on}$ and larger $I_{\rm d,max}$.\cite{Im2013_Nov}
}

A Schottky-like turn-on is observed, attributed to poor contact between the n$^+$GaN regrown regions and the 2DEGs.
Though not shown here, transfer length method (TLM) measurements revealed that the contact resistance between the metal and the regrown layers is 0.03 $\Omega$ mm, while the n$^+$GaN-to-2DEG contact resistance is considerably higher at $R_{\rm c} \approx 3.0$ $\Omega$ mm.
{ 
The elevated resistance is attributed to sub-optimal side-wall angles in the source and drain regions, combined with shadowing effects during regrowth by the SiO$_2$/Cr mask, both of which prevented intimate contact between the multi-channel structure and the regrown layers.
Steepening the side-walls and thinning the mask have since yielded substantial improvements, achieving $R_{\rm c}<0.1 $ $\Omega$ mm, and will be part of a future report.
}

Fig.~\ref{fig3}(b)-(d) show the $I_{\rm d}-V_{\rm gs}$ transfer characteristics and transconductance.
A low on/off ratio of 347 is observed, with the off-current limited by buffer leakage.
The latter was measured using circular contact pads with a radius of 27.5 $\mu$m for a total pad width of $W_{\rm pad}=173$ $\mu$m. 
{ The buffer leakage is attributed to an impurity-rich growth interface of the starting substrate.\cite{Cao2010,Wong2012}
Common MBE-based leakage suppression techniques include deep-level doping\cite{Tang2001,Storm2002}, nitridation\cite{Wong2012} or incorporation of thin AlN nucleation layers.\cite{Storm2004,Poblenz2005,Cao2010} 
}
{ Fig.~\ref{fig3}(d) shows the extrinsic transconductance, yielding $g_{\rm m}^{\rm max} = 363.5$ mS/mm when normalized by $W_{\rm eff}$, and 83.7 mS/mm for $W_{\rm g}$.}
{
The transconductance exhibit multiple discrete peaks corresponding to distinct conduction channels, while their superposition produces a transconductance baseline of $\sim200$ mS/mm, offering a promising pathway toward high linearity.
Reducing of access resistance, scaling dielectric thickness, and increasing the filling factor are expected to improve electrostatic control over the channels and further boost the transconductance.
}

\begin{figure}[ht!]
    \centering
    \includegraphics[width=0.8\linewidth]{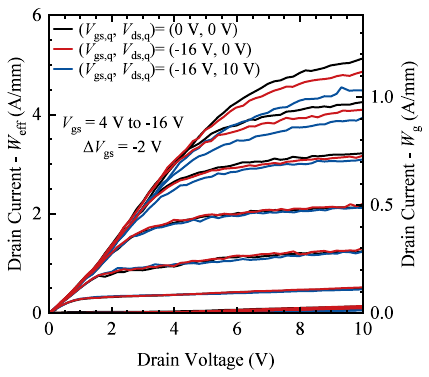}
    \caption{Pulsed output characteristics for a three-channel AlScN/GaN SLCFET, with $L_{\rm sd}=2$ $\mu$m, $L_{\rm fin} = 820$ nm, $L_{\rm g} = 200$ nm, $W_{\rm g} = 50$ $\mu$m, and $W_{\rm eff} = 11.5$ $\mu$m, normalized by $W_{\rm eff}$ (left) and $W_{\rm g}$ (right). The duty cycle is 1 ms and the pulse width is 500 ns.}
    \label{fig4}
\end{figure}

Pulsed output measurements are shown in Figure \ref{fig4}.
The drain current is measured under cold bias ($V_{\rm gs,q} = 0 {\text{ V}},V_{\rm ds,q}=0 {\text{ V}}$), gate lag ($V_{\rm gs,q} = -16 {\text{ V}},V_{\rm ds,q}=0 {\text{ V}}$), and drain lag conditions ($V_{\rm gs,q} = -16 {\text{ V}},V_{\rm ds,q}=10 {\text{ V}}$), using $V_{\rm ds}=0$ to 10 V, and $V_{\rm gs}=2$ to $-16$ V, with $\Delta V_{\rm gs} = -2$ V.
Duty cycle of 1 ms and pulse width of 500 ns are used.
Drain current collapse $\lesssim10\%$ is observed for both gate and drain lag measurements, which may be indicative of electronic trapping states along the gate and buffer layers respectively.

\begin{figure}[ht!]
    \centering
    \includegraphics[width=0.7\linewidth]{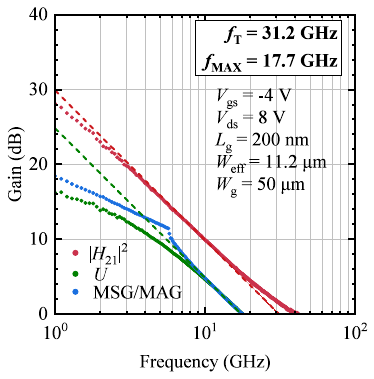}
    \caption{Current gain ($|H_{21}|^2$), maximum stable/available gain (MSG/MAG), and unilateral gain ($U$) measured at $V_{\rm ds}= 8$ V and $V_{\rm ds}= -10$ V for a three-channel AlScN/GaN SLCFET, with $L_{\rm sd}=2$ $\mu$m, $L_{\rm fin} = 820$ nm, $L_{\rm g} = 200$ nm, $W_{\rm g} = 2\times 25$ $\mu$m, and $W_{\rm eff} = 11.2$ $\mu$m. The current gain cut-off frequency ($f_{\rm T}$) and maximum oscillation frequency ($f_{\rm MAX}$) are {31.2} and 17.7 GHz respectively.}
    \label{fig5}
\end{figure}

Figure \ref{fig5} shows small-signal radio-frequency (RF) performance. 
The current gain, $\rm |H_{12}|^2$, maximum stable/available gain, $MSG/MAG$, and unilateral gain, $U$, are measured as a function of frequency.
The bias conditions are $V_{\rm gs} = -10$ V and $V_{\rm ds}=8$ V, which correspond to $I_{\rm d}=1.1$ A/mm and $g_{\rm m}=227$ mS/mm, normalized by $W_{\rm eff}$.
The current gain cut-off frequency $f_{\rm T}=33.4$ GHz and maximum oscillation frequency $f_{\rm MAX}=17.7$ GHz.
{The aforementioned high access resistance and significant buffer leakage drastically reduce device speed, limiting $f_{\rm T}/f_{\rm MAX}$ below those of state-of-the-art AlGaN/GaN SLCFETs of $f_{\rm T}>60$ GHz and $f_{\rm MAX}>150$ GHz.}\cite{Chang2019,Chang2020,Howell2023}
This demonstration of RF amplification by AlScN/GaN SLCFETs{, serving only as a proof-of-concept for the device architecture,} solidifies their potential for next generation electronics.
{ Subsequent device generations are expected to benefit from of optimally suited substrates for RF applications, as well as refined epitaxial growth schemes.}

The integration of novel materials and advanced device architectures could open the door to continued developments in GaN-based RF and power applications.
In this work, we report the realization of AlScN/GaN super-lattice castellated field effect transistors, and evaluate their DC and small-signal RF performance.
Normalized by effective active channel width, high output currents $>3$ A/mm and transconductance $>300$ mS/mm are achieved with a three-channel AlScN/GaN device, while current gain cut-off frequency of {31.2 }GHz and maximum oscillation frequency of 17.7 GHz are measured.
These results reflect the potential of AlScN/GaN SLCFETs as a platform for next generation RF devices. 


\section*{Acknowledgments}

{A.~A. and K.~N. contributed equally to this work. }
This work was supported in part by SUPREME, one of seven centers in JUMP 2.0, a Semiconductor Research Corporation (SRC) program sponsored by DARPA.
This prototype (or technology) was partially supported by the Microelectronics Commons Program, a DoW initiative, under award number N00164-23-9-G061.
This work was performed in part at the Cornell NanoScale Facility, a member of the National Nanotechnology Coordinated Infrastructure (NNCI), which is supported by the National Science Foundation (Grant NNCI-1542081).
All trademarks are the property of their respective owners.

\section*{Author Declarations}

\subsection*{Conflict of Interest}
The authors have no conflicts to disclose.
\section*{Data Availability}

The data that support the findings of this study are available from the corresponding author upon reasonable request.

\section*{References}
\bibliography{Ref}

\end{document}